\documentclass[bibauthoryear]{PHEA}
\usepackage{graphicx}
\usepackage{txfonts}

\usepackage{amsmath,amssymb,booktabs,array}
\usepackage{microtype}
\usepackage{placeins}
\usepackage[hidelinks]{hyperref}
\newcommand{\Req}{R_{\rm eq}}
\newcommand{\Teff}{T_{\rm eff}}
\newcommand{\EulerNumber}{\mathrm{e}}
\newcommand{\IntensityRef}{\citealp{ZhaoXu2026}}

\title{Semianalytic Modeling of Neutron Star Thermal X-Ray Pulse Profiles: Formulation, Validation, and Bayesian Inference}
\author{Xi Yang\inst{1}\and Tong Zhao\inst{1}\and Renxin Xu\inst{1}}
\institute{School of Physics, Peking University, Beijing 100871, China}
\authorrunning{Yang, Zhao \& Xu}
\titlerunning{Semianalytic Thermal X-ray Pulse Profiles}
\abstract{Bayesian inference of neutron-star masses, radii, and surface magnetic geometries from thermal X-ray pulse profiles requires millions of forward evaluations. Combining an analytic oblate Schwarzschild photon-transfer model with a closed-form intensity parameterization for a passively cooling hydrogen atmosphere (NSX), we construct an explicit approximate analytical expression for the observed spectral flux from a point-like emitting region on a rotating neutron star. Integrating the local flux over the visible surface allows us to treat noncircular emitting regions with spatially varying temperatures. We apply this calculation to uniform-temperature circular hotspots and to polar caps heated by magnetospheric currents. Against numerical ray tracing with four-dimensional NSX table interpolation, the semianalytic model reproduces the 0.3--1.5 keV band-integrated pulse profiles to within 1\%--1.4\% (2.4\%--3.3\% in 2D energy--phase space), with residuals dominated by the atmosphere fit rather than photon transfer. Relative to tabulated photon transfer and tabulated atmosphere intensities, the single-core speed-ups are 1.22 for point spots and 1.87 and 1.93 for the two current-heated caps. As an application, we perform GPU-accelerated Bayesian inference on synthetic eXTP observations for both hotspot prescriptions, recovering the injected radii, testing sensitivity against a numerical injection, and examining the resulting geometric degeneracies.}
\begin{document}
\let\linenumbers\nolinenumbers
\nolinenumbers

\setcounter{page}{1}
\maketitle

\section{Introduction}\label{sec:introduction}
Thermal X-ray pulse-profile modeling constrains neutron-star masses and radii through relativistic light bending and rotational Doppler effects, providing a direct astrophysical probe of the equation of state (EoS) of cold supranuclear matter while mapping the geometry of heated polar caps. Timing-spectroscopic observations with the \textit{Neutron Star Interior Composition Explorer} (NICER) have yielded mass--radius and surface-emission constraints for PSR~J0030+0451 \citep{Miller2019,Riley2019,Vinciguerra2024,Kini2026}, the massive pulsar PSR~J0740+6620 \citep{Miller2021,Riley2021,Salmi2024,Dittmann2024}, and the nearby millisecond pulsar PSR~J0437$-$4715 \citep{Choudhury2024,Miller2026J0437,Qi2026,Stammler2026}. Recent analyses have extended these measurements to PSR~J1231$-$1411 \citep{Salmi2024J1231,Qi2025} and PSR~J0614$-$3329 \citep{Mauviard2025,Miller2026J0614}, with PSR~J1231$-$1411 illustrating how strongly the inferred radius can depend on the assumed hotspot geometry and priors. Upcoming large-area timing observatories such as the \textit{enhanced X-ray Timing and Polarimetry} (eXTP) mission \citep{Watts2019} will deliver substantially higher photon counts, reducing statistical uncertainties and making forward-model accuracy and parameter-space coverage increasingly important.

A key modeling choice is how the surface temperature distribution $\Teff(\vartheta,\varphi)$ is prescribed. Standard analyses typically adopt phenomenological hotspots composed of one or more circular, annular, or crescent-shaped uniform-temperature regions whose locations, sizes, and temperatures vary independently \citep{Riley2019,Miller2019,Riley2023}. Although flexible, such geometric descriptions often admit multimodal degeneracies \citep{Vinciguerra2024}, and the non-antipodal emission regions inferred on PSR~J0030+0451 point to global multipolar magnetic fields beyond a centered dipole \citep{Bilous2019,Kalapotharakos2021}. These findings have motivated physical hotspot prescriptions that tie the emitting footprints and continuous surface temperature profiles directly to multipolar magnetic-field topologies and magnetospheric return currents \citep{Lockhart2019,HuangCurrent2026,HuangJoint2026}.

Regardless of how $\Teff(\vartheta,\varphi)$ is specified, computing a pulse profile reduces to evaluating the relativistic flux from each visible surface element and integrating over the stellar surface across photon energy and rotational phase \citep{Bogdanov2019,Riley2023}. Conventional implementations pair numerical photon transfer with four-dimensional table interpolation of the local atmospheric intensity in effective temperature, surface gravity, photon energy, and emission angle. While GPU parallelization accelerates numerical tables \citep{ZhouHuang2026}, combining realistic atmospheric emission with oblate Schwarzschild (OS) photon transfer in a single explicit flux formula has remained difficult, mainly for lack of an accurate closed-form atmospheric intensity and a validated analytic OS flux expression.

Recent analytical developments remove both obstacles. For global photon transport, the OS approximation embeds a rotationally flattened stellar surface in an exterior Schwarzschild spacetime \citep{Cadeau2007,Morsink2007,AlGendy2014}, pairing accurate analytical light-bending and lensing relations \citep{Beloborodov2002,Poutanen2020} with surface normal tilt and exact special-relativistic aberration. Building on this formalism, \citet{Yang2026} formulated a refined analytical OS transfer model and verified its flux accuracy against numerical ray tracing for isotropic blackbody emission. For the local radiation field, \citet{ZhaoXu2026} developed a compact analytical parameterization of the emergent spectral and angular intensity calibrated to numerical hydrogen atmospheres, covering both passively cooling \citep{Heinke2006} and return-current-heated \citep{Salmi2020} models in closed form.

In this work, we combine the analytic OS photon-transfer model of \citet{Yang2026} (built on \citealp{Morsink2007} and \citealp{Poutanen2020}) with the hydrogen-atmosphere intensity parameterization of \citet{ZhaoXu2026} into a unified, approximate analytical expression for the observed spectral flux from a point-like emitting region on a rotating neutron star. Summing this local flux expression over the visible surface extends the calculation directly to emitting regions of arbitrary shape and spatial temperature distribution. We apply this formulation to two contrasting surface models, free circular hotspots and magnetospheric current-heated polar caps, validate its flux accuracy and execution speed against numerical ray tracing and NSX table interpolation, and perform GPU-accelerated importance nested sampling \citep{Lange2023} on synthetic eXTP observations to test parameter recovery, cross-model radius sensitivity, and geometric degeneracies.

Section~\ref{sec:model} presents the local surface-element flux expression, its surface-integration extension, and the two concrete hotspot applications. Section~\ref{sec:validation} evaluates flux accuracy, component residuals, and execution times against numerical reference calculations. Section~\ref{sec:inference} applies the scheme to Bayesian inference on synthetic eXTP observations and analyzes the resulting physical correlations. Section~\ref{sec:conclusions} summarizes our conclusions and limitations. Technical details of the initially ingoing-ray continuation and the numerical reference settings are collected in Appendices~A and B.

\section{Semianalytic Pulse-Profile Formulation}\label{sec:model}

We summarize the standard oblate Schwarzschild surface-flux formulation \citep{Morsink2007,Bogdanov2019}, pairing the analytic light-bending approximation of \citet{Poutanen2020} as adopted by \citet{Yang2026} with the closed-form atmosphere parameterization of \citet{ZhaoXu2026}. As in existing surface-integration pulse-profile codes such as X-PSI \citep{Riley2023} and GPU-PPM \citep{ZhouHuang2026}, summing the local flux over the visible star accommodates emitting regions of arbitrary shape and temperature distribution.

\subsection{Local Surface-Element Flux and Surface Integration}\label{subsec:conventions}

We consider a neutron star of gravitational mass $M$, equatorial circumferential radius $\Req$, spin frequency $\nu$, and angular spin frequency $\Omega=2\pi\nu$, located at a distance $D$ and viewed at an inclination angle $i$ relative to the spin axis. Here $G$ is Newton's gravitational constant, $c$ is the speed of light, and $M_\odot$ is the solar mass. On the corotating stellar surface, we define the colatitude $\vartheta$ (measured from the spin axis) and longitude $\varphi$. At rotational emission phase $\phi_{\rm em}$, the azimuth of a surface element relative to the observer's meridian is $\ell=\varphi+\phi_{\rm em}$, into which an overall phase offset $\phi_0$ can be absorbed. Phases $\phi_{\rm em}$ and $\phi_{\rm arr}$ in the transfer equations are measured in radians (with offsets in cycles or degrees converted by $2\pi$ or $\pi/180$), and plots in cycles display $\phi_{\rm arr}/(2\pi)$ modulo unity.

Quantities measured in the local frame comoving with the stellar surface are denoted by primes: $E'$ is the local photon energy, $\mu'$ is the cosine of the emission angle relative to the local outward surface normal, and $I'_{E'}(\mu')$ is the specific spectral energy intensity. Integration of $\mu'I'_{E'}(\mu')$ over the outward hemisphere and photon energy defines the local effective temperature $\Teff$ via $F_{\rm bol}=\sigma_{\rm SB}\Teff^4$ (with $k_{\rm B}$ and $\sigma_{\rm SB}$ denoting the Boltzmann and Stefan--Boltzmann constants).

Following the standard oblate Schwarzschild flux formulation \citep{PoutanenBeloborodov2006,Morsink2007,Bogdanov2019}, consider a surface element at $(\vartheta,\varphi)$ with local radius $R(\vartheta)$, local compactness $u=2GM/[c^2R(\vartheta)]$, and local static-frame area $\mathrm{d}S$. Its contribution to the observed specific energy flux at distance $D$ is
\begin{equation}
    \mathrm{d}F_E=\sqrt{1-u}\,\Gamma_{\rm rot}\delta^4 I'_{E'}(\mu')\,
    \mathcal J\cos\beta\frac{\mathrm{d}S}{D^2},
    \label{eq:masterflux}
\end{equation}
where $\beta$ is the emission angle relative to the true outward surface normal in the local static frame, $\mathcal J$ is the gravitational light-bending Jacobian, and $\delta$ is the special-relativistic Doppler factor. Equivalently, \(\mathrm{d}F_E=\sqrt{1-u}\,\delta^3 I'_{E'}(\mu')\,\mathcal J\mu'\,\mathrm{d}S'/D^2\), where \(\mathrm{d}S'=\Gamma_{\rm rot}\mathrm{d}S\) is the comoving proper area, with \(\Gamma_{\rm rot}\) converting the azimuthal length of the element from the local static frame to the comoving frame \citep{Bogdanov2019}. The comoving photon energy and emission-angle cosine are $E'=E/(\delta\sqrt{1-u})$ and $\mu'=\delta\cos\beta$, with
\begin{equation}
    \delta=\frac{1}{\Gamma_{\rm rot}(1-\beta_{\rm rot}\cos\xi_v)},\qquad
    \beta_{\rm rot}=\frac{\Omega R\sin\vartheta}{c\sqrt{1-u}},
    \label{eq:doppler}
\end{equation}
where $\Gamma_{\rm rot}=(1-\beta_{\rm rot}^2)^{-1/2}$ is the rotational Lorentz factor and $\xi_v$ is the angle between the outgoing photon direction and the surface velocity in the local static frame. Standard numerical implementations commonly tabulate the light-bending and arrival-delay integrals from Schwarzschild geodesics and interpolate them during pulse-profile evaluation. Here the photon-transfer and atmosphere terms are evaluated with the analytic approximations of \citet{Poutanen2020} (as adopted by \citealp{Yang2026}) and \citet{ZhaoXu2026}, summarized below.

For any surface temperature map $\Teff(\vartheta,\varphi)$ discretized onto surface quadrature nodes $k$ with static-frame area weights $\Delta S_k$, the total observed specific energy flux at arrival phase $\phi_{\rm arr}$ is the sum of Equation~\eqref{eq:masterflux} over all visible ($\mu'_k>0$) emitting elements:
\begin{equation}
    F_E(\phi_{\rm arr})=\sum_{k:\,\mu'_k>0}\Delta F_{E,k}(\phi_{\rm arr}),
    \label{eq:surfacesum}
\end{equation}
yielding the differential photon number flux $N_E(\phi_{\rm arr})=F_E(\phi_{\rm arr})/E$.

\subsection{Analytic Photon-Transfer Kernel}\label{subsec:transfer}\label{subsec:integration}

To evaluate the geometric and relativistic transfer factors in Equation~\eqref{eq:masterflux} at each surface element, we apply the refined OS formalism of \citet{Yang2026}, which combines the oblate Schwarzschild approximation \citep{Morsink2007,Bogdanov2019} with the analytical light-bending approximation of \citet{Poutanen2020}. This model embeds a rotationally flattened surface in an exterior Schwarzschild metric and applies exact special-relativistic transformations between the corotating and local static frames (higher-order frame-dragging and quadrupole metric corrections were assessed by \citealp{Yang2026} and are omitted in both our semianalytic and numerical Schwarzschild comparisons below).

Following \citet{Yang2026}, we represent the rotationally deformed surface by the spheroidal profile
\begin{equation}
    R(\vartheta)=\frac{\Req\sqrt{1-e_\star^2}}
    {\sqrt{1-e_\star^2\sin^2\vartheta}},\qquad
    u(\vartheta)=\frac{2GM}{c^2R(\vartheta)},
    \label{eq:surface}
\end{equation}
where $R_{\rm p}$ is the polar radius and $e_\star=[1-(R_{\rm p}/\Req)^2]^{1/2}$ is matched to the empirical oblate shape relation of \citet{Morsink2007}. We retain the \citet{Morsink2007} shape relation for direct consistency with \citet{Yang2026}. Recent NICER analyses commonly adopt the updated universal relation of \citet{AlGendy2014}, which differs slightly in the higher-order spin dependence of the oblateness. The angle $\psi$ between the local radial vector and the observer's line of sight satisfies $\cos\psi=\cos i\cos\vartheta+\sin i\sin\vartheta\cos\ell$. The meridional slope $f_n$ sets both the normal tilt $\gamma=\arctan f_n$ toward the nearer pole and the static-frame area element \(\mathrm{d}S\):
\begin{equation}
    f_n=\frac{1}{\sqrt{1-u}}\frac{\mathrm{d}\ln R}{\mathrm{d}\vartheta},\qquad
    \mathrm{d}S=R^2\sin\vartheta\sqrt{1+f_n^2}\,\mathrm{d}\vartheta\,\mathrm{d}\varphi.
    \label{eq:surfacegeometry}
\end{equation}
With $\alpha$ denoting the static-frame photon emission angle relative to the radial vector and $\delta_{\rm m}$ the azimuthal angle between the photon's tangential projection and the direction of decreasing colatitude, the projection factor is $\cos\beta=\cos\alpha\cos\gamma+\sin\alpha\sin\gamma\cos\delta_{\rm m}$, and only outward escaping rays with $\mu'=\delta\cos\beta>0$ contribute to Equation~\eqref{eq:surfacesum}.

In an exterior Schwarzschild spacetime, a photon launched at radius $R$ with impact parameter $b$ ($\sin\alpha=(b/R)\sqrt{1-u}$) undergoes a deflection $\psi(b,R)$ given by the standard Schwarzschild geodesic integral \citep{PoutanenBeloborodov2006,Morsink2007}. Rather than numerically inverting this integral at each surface node and phase, we apply the analytical approximation of \citet{Poutanen2020} in terms of $x=1-\cos\alpha$ and $y=1-\cos\psi$ (distinct from the Cartesian displacement coordinates introduced in Section~\ref{subsubsec:huang}):
\begin{equation}
    x=(1-u)y\left[1+\frac{u^2y^2}{112}
        -\frac{\EulerNumber uy}{100}\left(\ln(1-y/2)+y/2\right)\right],
    \label{eq:bending}
\end{equation}
where $\EulerNumber$ is Euler's number, yielding the closed-form lensing Jacobian
\begin{align}
    \mathcal J & =\left|\frac{\partial\cos\alpha}{\partial\cos\psi}\right|_R
    =(1-u)\mathcal D,\label{eq:jacobian}                                     \\
    \mathcal D & =1+\frac{3u^2y^2}{112}
    -\frac{\EulerNumber uy}{100}\left[2\ln(1-y/2)
        +\frac{y(1-3y/4)}{1-y/2}\right].\label{eq:lensingfactor}
\end{align}
The observed arrival phase lags the emission phase by $\phi_{\rm arr}=\phi_{\rm em}+\Omega\Delta t$, where $\Delta t$ is evaluated using the analytical delay approximation of \citet{PoutanenBeloborodov2006} and \citet{Yang2026}. On an oblate surface, photons emitted near the limb can be launched slightly inward relative to the radial vector ($\alpha>\pi/2$) yet still escape past a turning point outside the star. The explicit reflected-angle continuation for $\alpha>\pi/2$, its lensing Jacobian, the continued delay, and the equatorial radial delay reference are given in Appendix~A. For each requested arrival phase $\phi_{\rm arr}$, we solve for $\phi_{\rm em}$ at each active surface node and sum Equation~\eqref{eq:masterflux} via Equation~\eqref{eq:surfacesum}.

\subsection{Closed-Form Atmospheric Specific Intensity}\label{subsec:intensity}

As thermal photons diffuse outward through a neutron-star atmosphere, the frequency dependence of opacity hardens the emergent spectrum relative to a blackbody, while the vertical temperature gradient induces angular beaming (limb darkening). To supply $I'_{E'}(\mu')$ at each surface node without four-dimensional table lookups in $(\Teff, g, E', \mu')$, we adopt the compact analytical parameterization of \citet{ZhaoXu2026}. Letting $g=GM/R(\vartheta)^2$ denote the local Newtonian surface gravity, we define the dimensionless thermal energy $\xi$, normalized surface gravity $g_r$, and combined temperature-gravity variable $Z$:
\begin{equation}
    \begin{gathered}
        \xi=\frac{E'}{k_{\rm B}\Teff},\qquad
        g_r=\frac{g}{2\times10^{14}\,{\rm cm\,s^{-2}}},\qquad
        \\
        Z=\frac{[k_{\rm B}\Teff/(0.10219979\,{\rm keV})]^{9/2}}{g_r},
        \label{eq:atmospherecoordinates}
    \end{gathered}
\end{equation}
where $0.10219979\text{ keV}$ sets the reference temperature scale of the fit. The comoving specific energy intensity factorizes into a normalized spectral kernel and an energy-dependent angular beaming profile:
\begin{equation}
    I'_{E'}(\mu')=
    \frac{\sigma_{\rm SB}\Teff^4}{\pi k_{\rm B}\Teff}
    \Phi(\xi,Z)\frac{K+\mu'^p}{K+2/(p+2)},
    \label{eq:intensity}
\end{equation}
with the generalized Bose--Einstein spectral kernel
\begin{equation}
    \Phi(\xi,Z)=\frac{\beta_s a^{s_\Phi}}
    {\Gamma(s_\Phi)\zeta_{\rm R}(s_\Phi)}
    \frac{\xi^n}{\exp(a\xi^{\beta_s})-1},\qquad
    s_\Phi=\frac{n+1}{\beta_s},
    \label{eq:spectralkernel}
\end{equation}
where $\Gamma(s_\Phi)$ and $\zeta_{\rm R}(s_\Phi)$ are the Euler gamma and Riemann zeta functions, ensuring exact unit spectral normalization ($\int_0^\infty\Phi\,\mathrm{d}\xi=1$) and bolometric flux conservation ($2\pi\int_0^\infty \mathrm{d}E'\int_0^1\mathrm{d}\mu'\,I'_{E'}(\mu')\mu'=\sigma_{\rm SB}\Teff^4$) at every surface element. The parameters $a$, $\beta_s$, and $n$ govern the spectral peak shift and high-energy hardening relative to a Planck spectrum ($a=\beta_s=1$, $n=3$), while $K$ and $p$ control the balance between isotropic and limb-darkened ($\mu'^p$) emission via power laws:
\begin{align}
    K & =k_1\xi^{k_2}Z^{k_3}g_r^{k_4},           &
    p & =p_1\xi^{p_2+p_3\ln\xi}Z^{p_4},\nonumber                          \\
    a & =a_0Z^{a_Z},                             & \beta_s & =b_0Z^{b_Z}.
    \label{eq:atmosphereshapes}
\end{align}

Table~\ref{tab:coefficients} lists the fixed calibration coefficients from \citet{ZhaoXu2026} for both a passively cooling, unmagnetized, fully ionized hydrogen atmosphere (NSX, \citealp{Heinke2006}) and a return-current-heated hydrogen atmosphere \citep{Salmi2020}. All flux comparisons and inference tests in this paper use the passive NSX hydrogen coefficients. Other compositions, strong magnetic fields, or return-current-heated atmospheres require separate calibration and validation.

\begin{table}[tbp]
    \centering\small
    \caption{Fixed Calibration Coefficients Used in Equations~\eqref{eq:spectralkernel} and \eqref{eq:atmosphereshapes} (\IntensityRef).}\label{tab:coefficients}
    \setlength{\tabcolsep}{4pt}
    \begin{tabular}{@{}lrr@{}}
        \toprule
        Coefficient & NSX hydrogen              & Heated hydrogen           \\
        \midrule
        $k_1$       & $4.80592285\times10^{-4}$ & $6.12192783\times10^{-4}$ \\
        $k_2$       & $2.05620112$              & $1.91037621$              \\
        $k_3$       & $0.395265253$             & $0.390481506$             \\
        $k_4$       & $0.0478843034$            & $0.0269532436$            \\
        $p_1$       & $0.305522834$             & $0.189587940$             \\
        $p_2$       & $0.443586021$             & $0.798876627$             \\
        $p_3$       & $0.0312071340$            & $-0.0354961294$           \\
        $p_4$       & $-0.000790744942$         & $-0.00664998522$          \\
        $a_0$       & $1.888249476$             & $1.528042591$             \\
        $a_Z$       & $-0.103688833$            & $-0.134679290$            \\
        $b_0$       & $0.597660199$             & $0.647876944$             \\
        $b_Z$       & $0.0528951391$            & $0.0668454494$            \\
        $n$         & $2.905924750$             & $2.705726540$             \\
        \bottomrule
    \end{tabular}
\end{table}

The parameterization is calibrated over the comoving domain $0.02\leq k_{\rm B}\Teff\leq0.45$ keV, $0.1\leq E'\leq3$ keV, $\xi\leq30$, and $13.7\leq\log_{10}[g/({\rm cm\,s^{-2}})]\leq14.6$, with angular beaming validated for $\mu'\geq0.2$ \citep{ZhaoXu2026}. Across this domain with \(\mu'\geq 0.2\), \citet{ZhaoXu2026} report point-wise median angular-beaming errors of \(0.506\%\) (NSX) and \(0.917\%\) (heated hydrogen) with a maximum of \(9.90\%\) for both models, normal-intensity (\(\mu'=1\)) median errors of \(3.666\%\) and \(4.220\%\) (maxima \(11.87\%\) and \(14.81\%\)), and combined spectral--angular maximum errors of \(22.95\%\) and \(25.38\%\). Larger point-wise deviations can occur at grazing angles (\(\mu'<0.2\)), where projected-area weighting suppresses the net flux contribution. Out-of-domain boundary handling for both AF and NT and dedicated cold-rim count tests are documented in Appendix~B.

\subsection{Absorption, Response, and Background}\label{subsec:counts}

Independently of the surface temperature prescription, the intrinsic photon flux $N_E(\phi_{\rm arr})=F_E(\phi_{\rm arr})/E$ from Equation~\eqref{eq:surfacesum} is attenuated by interstellar photoabsorption with transmission $\mathcal T(E;N_{\rm H})=\exp[-N_{\rm H}\sigma_{\rm ISM}(E)]$, where $N_{\rm H}$ is the hydrogen-equivalent column density and $\sigma_{\rm ISM}(E)$ is the absorption cross section per hydrogen nucleus computed with the \texttt{tbabs} model \citep{Wilms2000}.

Folding the absorbed flux through the detector effective area $A_{\rm eff}(E)$ (ARF) and redistribution matrix $R_i(E)$ (RMF) gives the expected count $\lambda_{ij}$ in detector channel $i$ and arrival-phase bin $j$:
\begin{equation}
    \lambda_{ij}=t_j\int \mathrm{d}E\,
    \bigl[\mathcal T(E;N_{\rm H})\overline N_{E,j}\bigr]
    A_{\rm eff}(E)R_i(E)+B_{ij},
    \label{eq:counts}
\end{equation}
where $\overline N_{E,j}$ is the exposure-weighted photon flux averaged over phase bin $j$, $t_j$ is the effective exposure time of bin $j$, and $B_{ij}=t_j b_i$ is the expected count from a phase-independent background rate $b_i$ in channel $i$.

\subsection{Concrete Applications: Surface Temperature Prescriptions}\label{subsec:surfaceemission}

With the per-element flux kernel, summation rule, and detector folding fixed in Sections~\ref{subsec:conventions}--\ref{subsec:counts}, any hotspot geometry is implemented simply by specifying its emitting footprint and local temperature map $\Teff(\vartheta,\varphi)$. Below we apply this unified scheme to two contrasting surface prescriptions.

\subsubsection{Application 1: Free Circular Two-hotspot Model}\label{subsubsec:twospots}

Our first application is the standard phenomenological prescription consisting of two non-overlapping circular hotspots ($h=1,2$) with independent locations, angular radii, and uniform effective temperatures. Spot $h$ is centered at $(\vartheta_h,\varphi_h)$ with angular radius $\rho_h$ and local effective temperature $T_h$, covering the spherical-angle cap
\begin{equation}
    \cos\vartheta\cos\vartheta_h+
    \sin\vartheta\sin\vartheta_h\cos(\varphi-\varphi_h)
    \geq \cos\rho_h .\label{eq:cap}
\end{equation}
Fixing $\varphi_1=0$ sets the reference meridian on the star, leaving the longitudinal separation $\Delta\varphi=\varphi_2-\varphi_1$ and the common phase offset $\phi_0$ as free parameters (strictly antipodal spots correspond to $\vartheta_2=\pi-\vartheta_1$ and $\Delta\varphi=\pi$). The parameter vector is
\begin{equation}
    \boldsymbol\theta_{\rm spot}=
    (M,\Req,i,D,\phi_0,\vartheta_1,\vartheta_2,
    \Delta\varphi,\rho_1,\rho_2,T_1,T_2).
\end{equation}

For extended circular caps, we discretize each cap into surface quadrature elements and evaluate Equation~\eqref{eq:surfacesum}, accounting for variations in local radius, normal tilt, rotational speed, and visibility across each spot. In the infinitesimal-spot limit ($\rho_h \ll 1$), the sum over each cap reduces to a single element at the spot center scaled by its comoving proper area \(S_h\).

\subsubsection{Application 2: Current-heated Polar-cap Model}\label{subsubsec:huang}

Our second application is a physically motivated prescription that links the emitting footprints and continuous surface temperature maps to magnetospheric return-current heating. We adapt the analytical multipolar polar-cap current template of \citet{HuangCurrent2026} to an off-center, coaxial dipole--quadrupole magnetic field following \citet[Appendix~A]{HuangJoint2026}. This coaxial, axisymmetric dipole--quadrupole ansatz excludes more general tilted or non-axisymmetric quadrupolar fields.

We align the Cartesian $z$-axis with the spin axis and orient the magnetic axis $\widehat{\boldsymbol m}=(\sin\zeta,0,\cos\zeta)$ at magnetic inclination $\zeta$ in the $x$--$z$ plane. Let $\boldsymbol s$ denote the spatial displacement of the magnetic point source from the stellar center inside the oblate star. In source-centered dimensionless coordinates $\boldsymbol r'=(\boldsymbol r-\boldsymbol s)/\Req$ with magnetic spherical angles $(\vartheta',\varphi')$ relative to $\widehat{\boldsymbol m}$, the axisymmetric dipole--quadrupole field $\boldsymbol B \propto \nabla\alpha_B\times\nabla\beta_B$ is given by the normalized Euler potentials
\begin{equation}
    \begin{gathered}
        \alpha_B=\frac{\sin^2\vartheta'}{r'}+
        q_B\frac{\sin^2\vartheta'\cos\vartheta'}{r'^2},
        \\
        \beta_B=\varphi',\qquad
        \boldsymbol B\propto\nabla\alpha_B\times\nabla\beta_B,
        \label{eq:magneticpotentials}
    \end{gathered}
\end{equation}
where $r'=|\boldsymbol r'|$, $\boldsymbol r$ is the position vector from the stellar center, $\alpha_B$ labels magnetic flux surfaces, $\beta_B$ is the magnetic azimuth, and $q_B$ sets the strength and polarity of the coaxial quadrupole. Following \citet[Eq.~56]{HuangCurrent2026} with fixed geometric factor $\kappa=1$, we tie the signed dimensionless quadrupolar current amplitude $\eta_{\rm signed}=\operatorname{sgn}(q_B)\,\eta$ directly to $q_B$ via $\eta_{\rm signed}=\sqrt{2/3}\,q_B\,\Omega\Req/c$, where $\eta=\sqrt{2/3}\,|q_B|\,\Omega\Req/c \ge 0$ is its magnitude and the sign of $q_B$ restores the quadrupole polarity in the current template.

The northern and southern magnetic branches are indexed by $\sigma=\operatorname{sgn}[(\boldsymbol r-\boldsymbol s)\cdot\widehat{\boldsymbol m}]$. Open field lines extending beyond the light cylinder are bounded by $\alpha_{0,\pm}$:
\begin{align}
    f_\pm          & =f_{\rm open}\exp(\mp\Delta_f/2),\nonumber \\
    \alpha_{0,\pm} & =f_\pm\sqrt{\frac32}\,
    \frac{\Omega\Req}{c}(1+0.2\sin^2\zeta),
    \label{eq:opencutoff}
\end{align}
where $f_{\rm open}>0$ sets the overall open-flux boundary scale and $\Delta_f=\ln(f_-/f_+)$ parameterizes a north--south asymmetry between the two branches, generalizing the common-cutoff prescription of \citet{HuangJoint2026}.

Within the open field-line bundle ($0<\alpha_B<\alpha_{0,\sigma}$), we set \(\chi_{\rm h}=1\) where the orthonormal four-current \(J^{\hat a}=(\rho_e,\boldsymbol j)\) is spacelike, \(|\boldsymbol j|^2-\rho_e^2>0\) in units with \(c=1\), and set \(\chi_{\rm h}=0\) elsewhere. Here \(\rho_e\) is the local Goldreich--Julian charge density in the adopted force-free model. A spacelike four-current cannot be sustained by a single sign of charge moving below \(c\), providing the clearest physical requirement for pair production and return-particle bombardment of the polar cap. The prescription of \citet{HuangCurrent2026} and \citet{HuangJoint2026} additionally allows heating where \(\rho_e J^r<0\) (with positive \(J^r\) denoting outward electric current), which can also be satisfied by timelike regions with smaller current magnitudes (\(|\boldsymbol j|<|\rho_e|\)). Following the simplification of \citet{Lockhart2019}, we retain only the spacelike region. In off-center fields, neglecting heating by volume return currents can alter the heated footprint \citep{HuangChen2025}. We use this mask for both the forward-model comparison and the synthetic current-heated inference.

Adopting the fourth-root current-dependent heating law and boundary taper $1 - r_c^2$ (with $r_c^2=\alpha_B/\alpha_{0,\sigma}$) of \citet{HuangCurrent2026}, the local effective temperature supplied to each surface element in Equation~\eqref{eq:surfacesum} is
\begin{equation}
    \Teff=T_0\chi_{\rm h}
    \left[|\widehat{\boldsymbol j}|
        \max\left(1-\frac{\alpha_B}{\alpha_{0,\sigma}},0\right)\right]^{1/4}.
    \label{eq:heating}
\end{equation}
Here $\widehat{\boldsymbol j}$ is the dimensionless spatial current in radius-normalized units, related to the geometric-unit current $J^{\hat a}_{\rm code}$ by $\widehat J^{\hat a}=r_\star^4J^{\hat a}_{\rm code}$ with $r_\star=\Req/(GM/c^2)$, and $T_0$ is a global temperature normalization absorbing the conversion efficiency from magnetospheric current to deposited surface heat flux $\sigma_{\rm SB}T_0^4$.

Unlike the joint-inference model of \citet{HuangJoint2026}, which includes a cold-surface temperature floor and separate normalizations for the two magnetic branches, we set the surface floor to zero, omit inactive cells ($\chi_{\rm h}=0$) from the surface sum, and adopt a single scale $T_0$ for both branches. Although Equation~\eqref{eq:opencutoff} allows north--south asymmetry via $\Delta_f$, our inference tests in Section~\ref{sec:inference} fix $\Delta_f=0$ and $f_{\rm open}=1$. All flux comparisons and inference tests below impose passive NSX hydrogen intensities on this current-heated temperature map rather than a self-consistently heated atmosphere model.

\section{Accuracy and Computational Performance}\label{sec:validation}

We now validate the unified semianalytic scheme on both hotspot applications against a numerical reference calculation. To separate photon-transfer and atmosphere-modeling effects, we compare three combinations: AF (\textit{Analytic transfer + Formula intensity}), AT (\textit{Analytic transfer + Tabulated NSX intensity}), and NT (\textit{Numerical transfer + Tabulated NSX intensity}). Throughout both applications, NT uses precomputed Schwarzschild propagation tables with four-dimensional NSX interpolation as the numerical reference, with direct geodesic integration used to verify table accuracy. Numerical settings, convergence checks, and timing-environment details are collected in Appendix~B.

To quantify the discrepancy between AF (or AT) and NT for any sampled quantity $X$ (2D energy--phase fluxes, 1D band profiles, or binned detector counts), we compute the relative $L_2$ (normalized root-mean-square, RMS) error:
\begin{equation}
    \epsilon_2[X]=\left[\frac{\sum_a(X_a^{\rm AF}-X_a^{\rm NT})^2}
        {\sum_a(X_a^{\rm NT})^2}\right]^{1/2},
    \label{eq:fluxresiduals}
\end{equation}
where $a$ runs over all sampled elements of $X$. Table~\ref{tab:validation_summary} consolidates the accuracy and single-core CPU timing comparisons across both hotspot applications.

\begin{table*}[tbp]
    \centering\small
    \caption{Summary of Flux Accuracy and Single-core CPU Execution Times Across Both Hotspot Applications. Relative $L_2$ errors are defined in Equation~\eqref{eq:fluxresiduals} against the tabulated numerical reference (NT) using comoving surface areas. The AT column isolates the analytic photon-transfer error relative to tabulated NT. Single-core execution times are measured on the same CPU core (benchmarking environment and direct-integration check in Appendix~B.1), and NT/AF gives the speed-up relative to tabulated NT.}
    \label{tab:validation_summary}
    \setlength{\tabcolsep}{5pt}
    \begin{tabular}{@{}llrrrrrrr@{}}
        \toprule
        Case     & Grid ($N_E\times N_\phi$)           & \shortstack{AF 2D                                                \\error [\%]} & \shortstack{AF band\\error [\%]} & \shortstack{AT 2D\\error [\%]} & \shortstack{AF\\{}[ms]} & \shortstack{AT\\{}[ms]} & \shortstack{NT\\{}[ms]} & NT/AF \\
        \midrule
        Two-spot & $24\times 32$ (point spots)         & 2.365             & 0.973 & 0.076 & 0.478 & 0.605 & 0.585 & 1.22 \\
        H1       & $49\times 128$ ($16\times 16$/hem.) & 3.231             & 1.143 & 0.034 & 385   & 710   & 721   & 1.87 \\
        H2       & $49\times 128$ ($16\times 16$/hem.) & 3.268             & 1.414 & 0.067 & 423   & 801   & 816   & 1.93 \\
        \bottomrule
    \end{tabular}
\end{table*}

\subsection{Free Circular Two-hotspot Accuracy}\label{subsec:freevalidation}

We first test the free circular two-hotspot application in the small-spot limit of Section~\ref{subsubsec:twospots}, where Equation~\eqref{eq:surfacesum} reduces to the two-element sum
\begin{equation}
    F_E(\phi_{\rm arr})=\frac{1}{D^2}\sum_{h=1}^{2}
    \sqrt{1-u_h}\,\delta_h^4\mathcal J_h\cos\beta_h\,
    I'_{E'_h}(\mu'_h)S_h,
    \label{eq:twopointflux}
\end{equation}
evaluated at the emission phases of the two spot centers with prescribed comoving area $S_h$. We adopt $M=1.5\,M_\odot$, $\Req=12$ km, $\nu=300$ Hz, $i=65^\circ$, and $D=1.2$ kpc, with antipodal spots at $\vartheta_1=50^\circ$, $\vartheta_2=130^\circ$, $\Delta\varphi=180^\circ$, $S_1=S_2=1\,{\rm km}^2$, $k_{\rm B}T_1=0.12$ keV, $k_{\rm B}T_2=0.18$ keV, and $\phi_0=0.017$ cycles. Both AF and NT evaluate the per-area flux at each spot center and scale it by $S_h=1\,{\rm km}^2$ to isolate radiation and photon-transfer differences (finite-cap integration is used in Section~\ref{sec:inference}). We evaluate $F_E(\phi_{\rm arr})$ over 0.3--1.5 keV on a uniform grid of 24 energy bins ($\Delta E=0.05$ keV) and 32 rotational phase bins, defining the band-integrated pulse profile via $F_j=\sum_{i=1}^{24}F_{E_i}(\phi_j)\Delta E$. On this grid, tabulated NT reproduces direct geodesic integration to a relative $L_2$ difference of $1.79\times10^{-8}$ (Appendix~B.1).

\begin{figure*}[tbp]
    \centering
    \includegraphics[width=\linewidth]{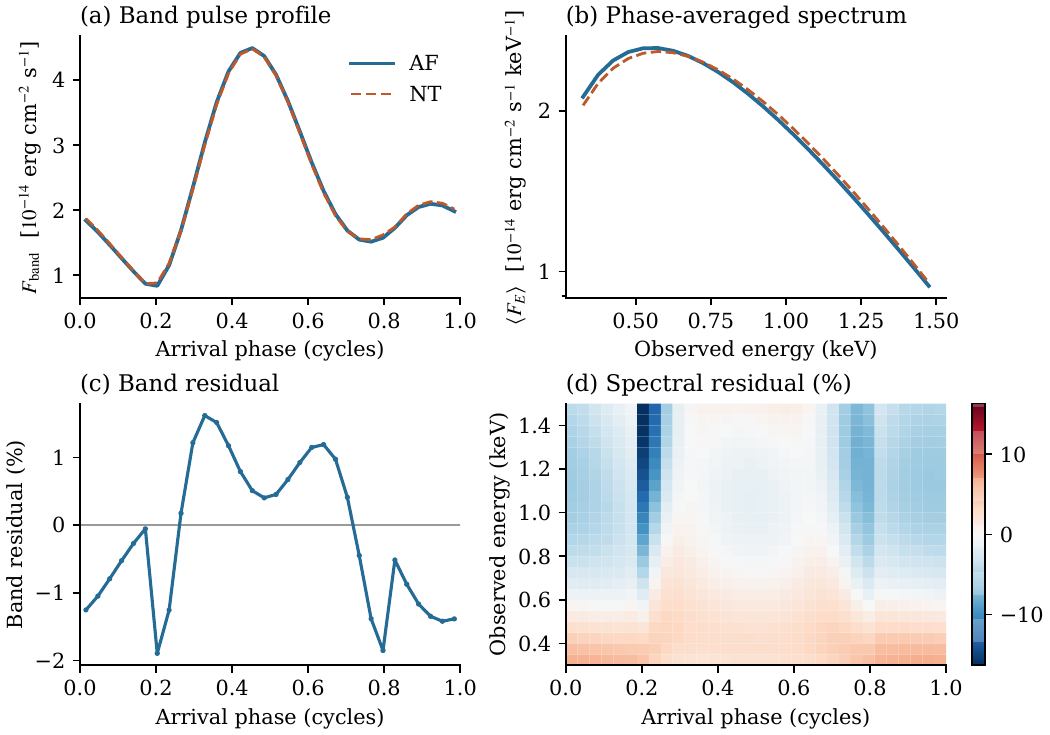}
    \caption{Flux comparison for two uniform-temperature hotspots. Comparison between the semianalytic (AF, blue solid) and numerical (NT, orange dashed) forward calculations for the free circular two-hotspot model with an NSX atmosphere, evaluated on a $24\times 32$ energy-phase grid. (a) Band-integrated (0.3--1.5 keV) pulse profiles. (b) Phase-averaged energy spectra. (c) Band pulse-profile residuals normalized by the phase-mean numerical flux, $(F^{\rm AF}-F^{\rm NT})/\langle F^{\rm NT}\rangle$. (d) Pointwise fractional spectral residuals $F_E^{\rm AF}/F_E^{\rm NT}-1$ (in percent) across energy and arrival phase. The plotted NT curve uses direct geodesic integration. On this grid its relative $L_2$ difference from tabulated NT is $1.79\times10^{-8}$.}
    \label{fig:nsxcomparison}
\end{figure*}

Figure~\ref{fig:nsxcomparison} and Table~\ref{tab:validation_summary} show that AF reproduces the 0.3--1.5 keV band profile to better than $1\%$ and the 2D energy--phase flux to $2.4\%$, with a phase-averaged spectral RMS of $2.21\%$, a mean-flux offset of $-0.14\%$, and a pulse-shape RMS of $1.10\%$. Isolating the two approximations shows that the closed-form atmosphere fit drives almost the entire discrepancy ($2.36\%$ when only the atmosphere is analytic), whereas analytic photon transfer (AT) agrees with tabulated NT to $0.08\%$ (Table~\ref{tab:validation_summary}). The largest pointwise deviation ($16.3\%$, Figure~\ref{fig:nsxcomparison}d) occurs at $E=1.475$ keV near the flux minimum ($\phi_{\rm arr}=0.203$), where the hotter spot is viewed near the grazing-angle boundary ($\mu'\approx 0.2$) on the exponentially suppressed Wien tail ($\xi\gg 1$), so its impact on the band-integrated profile is negligible. Folding these predictions through the eXTP response of Section~\ref{sec:inference} gives relative RMS differences of $1.91\%$ in source counts and $0.84\%$ in total counts across 20 channels and 32 phases.

\subsection{Current-heated Polar-cap Accuracy}\label{subsec:huangresults}

We next validate the scheme on the current-heated polar-cap model of Section~\ref{subsubsec:huang} for two representative configurations: H1 (a centered dipole--quadrupole field) and H2 (an off-center dipole--quadrupole field with north--south open-flux asymmetry), both at $D=1.2$ kpc with $\phi_0=0.017$ cycles and $f_{\rm open}=1$. Their parameter sets $(M/M_\odot,R_{\rm eq}/{\rm km},\nu/{\rm Hz},i,\zeta,q_B,k_{\rm B}T_0/{\rm keV},x,y,z,\Delta_f)$ are
\begin{align}
    {\rm H1}: & \ (1.5,12,300,65^\circ,50^\circ,0.6,0.20,0,0,0,0),\nonumber       \\
    {\rm H2}: & \ (1.8,11,300,60^\circ,40^\circ,-0.4,0.25,0.15,0.06,-0.08,-0.30),
\end{align}
where $(x,y,z)=\boldsymbol s/\Req$ is the dimensionless magnetic-source displacement vector. To resolve the continuous spectral and phase variations of extended, non-circular caps, we evaluate unabsorbed 0.3--1.5 keV profiles on a denser grid of 49 energies and 128 arrival phases, summing Equation~\eqref{eq:surfacesum} over $16\times 16$ radial and azimuthal nodes per magnetic hemisphere. Doubling the NT surface quadrature to $32\times 32$ nodes per hemisphere and switching to the refined propagation table (Appendix~B.1) shifts the NT spectral flux by at most $8.40\times10^{-4}$ (H1) and $1.45\times10^{-4}$ (H2) relative to the reference mean at each energy, confirming numerical convergence. For H1 and H2, the emitting elements sampled here lie within the temperature and surface-gravity ranges of the NSX table. Appendix~B.2 describes the treatment of the NSX table boundaries and quantifies the flux outside the calibration domain of the analytic intensity formula.

\begin{figure*}[tbp]
    \centering
    \includegraphics[width=\linewidth]{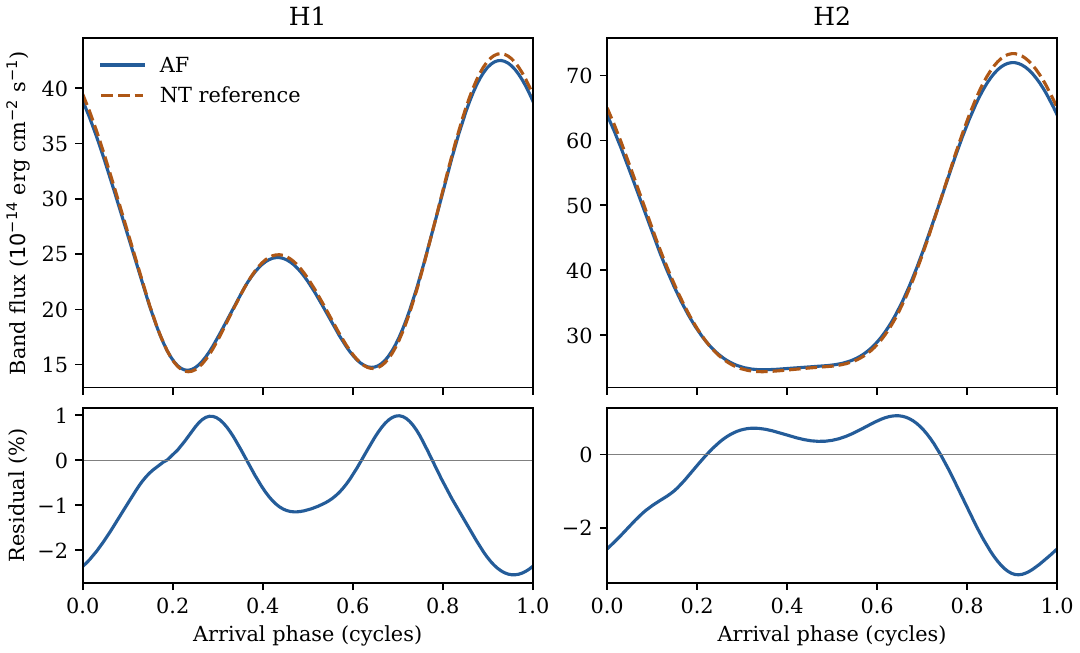}
    \caption{Flux comparison for current-heated polar caps. Using comoving surface areas and an NSX atmosphere, we compare the semianalytic (AF, blue solid) and refined numerical (NT, orange dashed) profiles for H1 (left) and H2 (right). The upper panels show the unabsorbed 0.3--1.5 keV pulse profiles in physical flux units, and the lower panels display the fractional residuals $(F^{\rm AF}-F^{\rm NT})/\langle F^{\rm NT}\rangle$ in percent.}\label{fig:huangprofiles}
\end{figure*}

Figure~\ref{fig:huangprofiles} and Table~\ref{tab:validation_summary} show the same error hierarchy as in the point-spot test. Energy integration lowers the 2D residuals ($\approx 3.2\%$--$3.3\%$) to $1.1\%$--$1.4\%$ in the band profiles. Comparing all four transfer--atmosphere combinations at $16\times 16$ quadrature confirms that the closed-form atmosphere accounts for virtually the entire residual ($3.23\%$ for H1 and $3.26\%$ for H2 when only the atmosphere is analytic), while analytic photon transfer (AT) agrees with tabulated NT to better than $0.07\%$ (Table~\ref{tab:validation_summary}). Folding the $32\times 32$ quadrature predictions through the eXTP response yields detector-space RMS differences of $2.47\%$ (H1) and $2.64\%$ (H2) in source counts, or $2.21\%$ and $2.47\%$ in total counts once background is included. These count differences are evaluated at fixed H1 and H2 parameters. Section~\ref{subsec:freeinference} examines how the choice of forward model affects the inferred radius for the separate circular-hotspot observation.

\subsection{Computational Performance}\label{subsec:performance}

Table~\ref{tab:validation_summary} compares single-core CPU evaluation times for AF, AT, and tabulated NT across both hotspot applications (hardware and timing settings are documented in Appendix~B.1). Relative to tabulated NT, AF achieves speed-ups of $1.22$ on the $24\times 32$ point-spot grid and $1.87$ (H1) and $1.93$ (H2) for the full extended-cap calculations (emitting-map construction, photon transfer, intensity evaluation, and energy integration). In all three cases, AT and tabulated NT run at nearly the same speed (AT/AF ratios of $1.27$, $1.84$, and $1.89$), showing that the speed-up comes from replacing four-dimensional NSX table lookups with the closed-form atmosphere formula. Because intensity evaluations scale linearly with energy resolution, the AT/AF ratio for point spots rises from $1.27$ at 24 bins to $1.85$ at 120 bins and $2.06$ at 240 bins, averaging $1.78$ across 32 distinct parameter sets at 120 bins (Appendix~B.1).

\section{Bayesian Inference Applications}\label{sec:inference}

To test parameter recovery and examine physical degeneracies within our unified scheme, we generate and fit synthetic X-ray pulse profiles for both hotspot applications.

We simulate observations corresponding to an exposure time of $1.6\times10^6$ s across 20 detector energy channels spanning 0.5--1.5 keV and 32 rotational phase bins, adopting the instrument response (ARF/RMF) and background files of the Spectroscopic Focusing Array (SFA) onboard the \textit{enhanced X-ray Timing and Polarimetry} (eXTP) mission (version \texttt{v20241125}). We fix the interstellar column density at $N_{\rm H}=10^{20}\,{\rm cm^{-2}}$ and include a phase-independent background rate of $0.08396\,{\rm counts\,s^{-1}}$ summed over the analysis band. We fix the background rate here to isolate geometric and radiative-transfer recovery. In real observations, background uncertainties must be marginalized over or constrained with auxiliary data, which broadens the inferred radius and temperature posteriors \citep{Miller2019,Riley2019}. Synthetic data counts $k_{ij}$ in channel $i$ and phase bin $j$ are drawn from a Poisson distribution with mean $\lambda_{ij}$ given by Equation~\eqref{eq:counts}, and parameter inference uses the exact Poisson log-likelihood:
\begin{equation}
    \ln\mathcal L=\sum_{ij}\left[k_{ij}\ln\lambda_{ij}-\lambda_{ij}-\ln(k_{ij}!)\right].
    \label{eq:poissonlikelihood}
\end{equation}

In our inference parameterization, $\delta\varphi=\Delta\varphi-\pi$ measures the longitudinal departure of the second hotspot from an exactly antipodal configuration, $q_D=(D/1.2\,{\rm kpc})^2$ is the squared distance scaling factor relative to the injected distance of $1.2$ kpc, and $(x,y,z)=\boldsymbol s/\Req$ are the dimensionless Cartesian components of the magnetic-source displacement. In both inference tests, we fix the gravitational mass to $M=1.5\,M_\odot$ and spin frequency to $\nu=300$ Hz to represent a controlled test case analogous to a pulsar with a tight radio-timing mass measurement. Allowing $M$ to vary with an informative Gaussian radio prior, as is standard in real-data analyses, would increase the sampling dimension and introduce the well-known compactness ($M/\Req$) correlation, thereby broadening the marginal radius constraints.

The prior distributions are summarized in Table~\ref{tab:priors}. We enforce non-overlapping circular caps. Both models use \(8\leq\Req\leq19.9\) km. At the adopted mass and spin, the polar radius at the lower bound is 7.971 km, above the multiple-image threshold of approximately \(3.52GM/c^2=7.80\) km \citep{Bogdanov2019}, and the upper bound lies within the adopted NSX gravity range for the circular spots. The circular-spot temperatures are restricted to \(0.05\leq k_{\rm B}T_h\leq0.45\) keV. For the current-heated fit, \(k_{\rm B}T_0\) has the prior \(U[0.05,0.7]\) keV, setting the global normalization of Equation~\eqref{eq:heating} rather than the local effective temperature \(\Teff\) directly.

\begin{table*}[tbp]
    \centering\small
    \caption{Prior Distributions Adopted for the Two Hotspot Models. A dash denotes a parameter not used in that model, and $U[a,b]$ denotes a uniform prior on $[a,b]$.}\label{tab:priors}
    \begin{tabular}{lll}
        \toprule
        Parameter                         & Free circular hotspots           & Current-heated hotspots                            \\
        \midrule
        $\Req$ [km]                       & $U[8,19.9]$                      & $U[8,19.9]$                                        \\
        $\cos i$                          & $U[-1,1]$                        & same                                               \\
        $\cos\vartheta_1,\cos\vartheta_2$ & $U[0,1],U[-1,1]$                 & ---                                                \\
        $\rho_1,\rho_2$ [deg]             & $U[0,90]$                        & ---                                                \\
        $\delta\varphi$ [deg]             & $U[-180,180)$                    & ---                                                \\
        $k_{\rm B}T_1,k_{\rm B}T_2$ [keV] & $U[0.05,0.45]$                   & ---                                                \\
        $\cos\zeta$                       & ---                              & $U[0,1]$                                           \\
        $q_B$                             & ---                              & $U[-2,2]$                                          \\
        $k_{\rm B}T_0$ [keV]              & ---                              & $U[0.05,0.7]$                                      \\
        $\phi_0$ [cycles]                 & $U[-0.25,0.25]$                  & same                                               \\
        $q_D$                             & $p(q_D)\propto1/q_D$, $[0.25,4]$ & same                                               \\
        $(x,y,z)$                         & ---                              & uniform volume in Eq.~\eqref{eq:displacementprior} \\
        \bottomrule
    \end{tabular}
\end{table*}

To ensure that the displaced multipolar point source remains well inside the oblate neutron star, the dimensionless displacement $(x,y,z)$ is assigned a uniform volume prior within a concentric oblate ellipsoid scaled to half the stellar dimensions (with physical equatorial and polar semiaxes $0.5\Req$ and $0.5R_{\rm p}$, respectively):
\begin{equation}
    \frac{x^2+y^2}{0.5^2}+\frac{z^2}{[0.5\sqrt{1-e_\star^2}]^2}\leq1.
    \label{eq:displacementprior}
\end{equation}
Defining the normalized ellipsoidal volume coordinate \(u_V=[(x^2+y^2)/0.5^2+z^2/(0.5^2(1-e_\star^2))]^{3/2}\), a uniform spatial volume prior corresponds to \(u_V\sim U[0,1]\) at any given stellar radius.

Because the source distance enters the expected source counts purely as an overall inverse-square flux normalization ($\propto D^{-2} \propto q_D^{-1}$), we marginalize over $q_D$ semianalytically at every likelihood call rather than sampling it as an active nested-sampling dimension. Specifically, adopting a scale-invariant log-uniform prior $p(q_D)\propto 1/q_D$ on $q_D\in[0.25,4]$, we compute the marginalized likelihood over the remaining parameter vector $\boldsymbol\eta$ via one-dimensional quadrature:
\begin{equation}
    \mathcal L_{\rm marg}(\boldsymbol\eta)=\frac{1}{\ln16}
    \int_{0.25}^{4}\mathcal L(\boldsymbol\eta,q_D)\frac{\mathrm{d}q_D}{q_D},
    \label{eq:distancemarginal}
\end{equation}
which requires only rescaling the predicted source counts without recomputing photon transfer or detector convolution. Once nested sampling converges, we draw $q_D$ from its exact 1D conditional posterior for each sample of $\boldsymbol\eta$ to reconstruct the full joint posterior distribution. Likelihood evaluations are executed on a single NVIDIA Tesla V100S-PCIE-32GB GPU coupled to the importance nested sampler \textsc{Nautilus} \citep{Lange2023}.

\subsection{Free Circular Two-hotspot Model}\label{subsec:freeinference}

For the free circular two-hotspot test, we infer the 11 parameters listed in Table~\ref{tab:freeposterior}, including the marginalized distance parameter. The synthetic Poisson realization contains \(866{,}532\) counts. We use 800 live points, four networks, batches of 256 likelihood evaluations, and \(f_{\rm live}=0.01\). Two independent sampling runs on this realization reached the target of 10,000 effective samples after \(175{,}104\) and \(206{,}336\) likelihood evaluations, respectively. The largest absolute difference between the two weighted posterior medians, normalized by the root mean square of the two posterior standard deviations for each parameter, is \(0.035\) for \(\rho_1\) (a shift of \(0.053^\circ\)). We report the first run below.

\begin{figure*}[!tp]
    \centering
    \includegraphics[width=.94\linewidth]{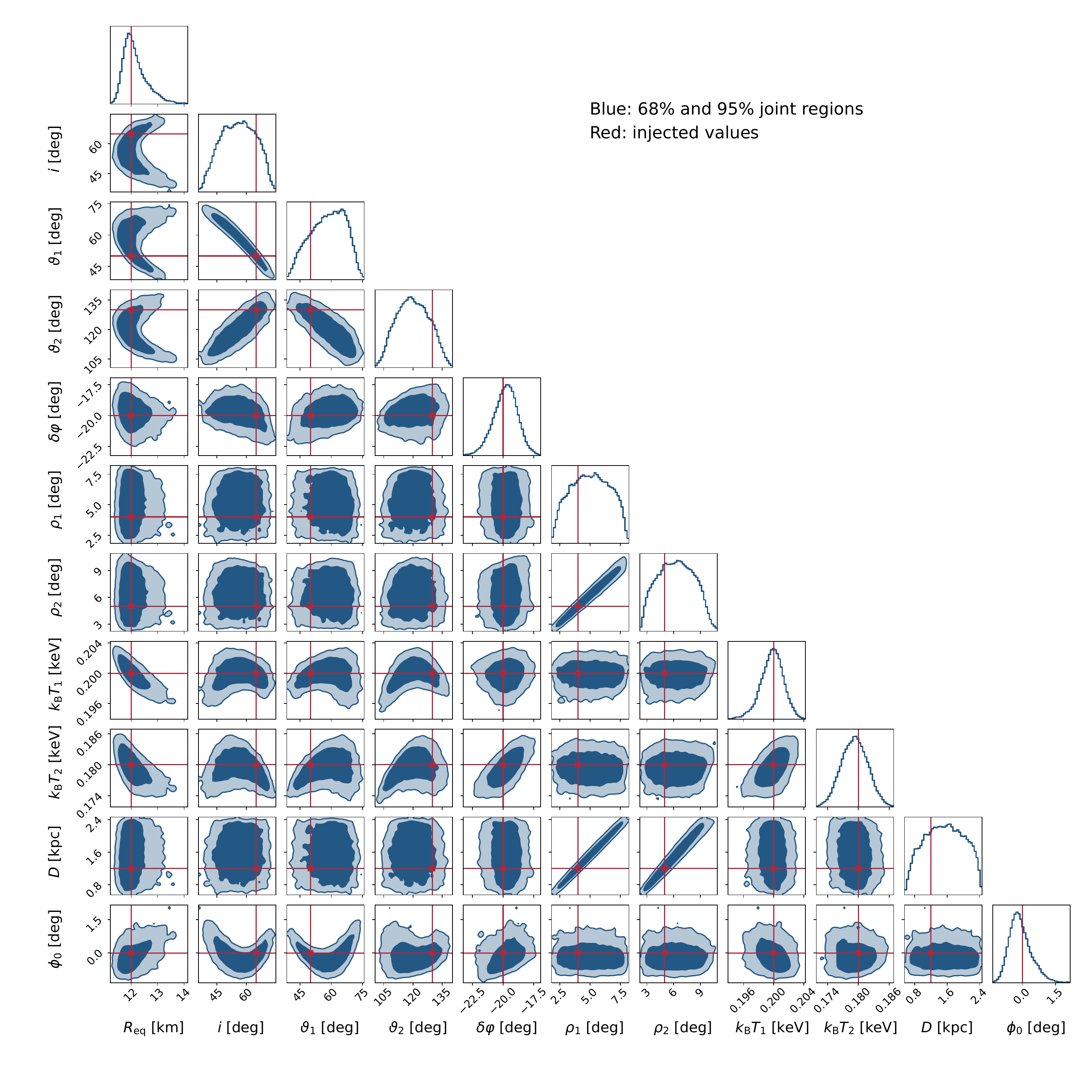}
    \caption{Posterior constraints for free circular hotspots. Corner plot of the 1D and 2D marginalized posterior distributions (blue) for the free circular two-hotspot model, compared against the injected truth values (red solid lines). Contours enclose nominal 68\% and 95\% probability regions. Radius is in km, angles in degrees, temperatures in keV ($k_{\rm B}T_h$), and phase offset in degrees, as in Table~\ref{tab:freeposterior}.}
    \label{fig:freeposterior}
    \medskip
    \centering
    \includegraphics[width=.38\linewidth]{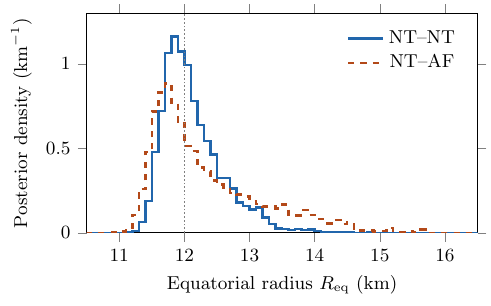}
    \caption{Marginal equatorial-radius posteriors from fitting the same NT-generated circular-hotspot counts with NT (solid) and AF (dashed). The dotted vertical line marks the injected radius of \(12\) km. Both densities are normalized and computed from the weighted samples in \(0.1\) km bins.}
    \label{fig:free-radius-crossfit}
\end{figure*}

Table~\ref{tab:freeposterior} and Figure~\ref{fig:freeposterior} show the posterior. The inferred equatorial radius is \(\Req = 12.053^{+0.538}_{-0.305}\) km, the primary hotspot temperature is \(k_{\rm B}T_1 = 0.19986^{+0.00136}_{-0.00152}\) keV, and the physical distance is \(D = 1.535^{+0.529}_{-0.521}\) kpc. The injected values of \(12\) km, \(0.20\) keV, and \(1.2\) kpc all lie within their central \(68\%\) credible intervals.

Marginalizing over \(q_D\) gives a wall-clock speedup of \(2.28\)--\(2.31\) relative to sampling it directly on the same circular-hotspot data, GPU, and \textsc{Nautilus} settings (including the stopping target of \(10{,}000\) effective samples). The 11-dimensional direct fit, with a uniform prior on \(\ln q_D\) over \([\ln 0.25,\ln 4]\), required \(568{,}320\) likelihood evaluations in \(3476.3\) s, compared with \(1505.4\) and \(1523.4\) s for the two 10-dimensional marginalized fits (including checkpoint writes and excluding initialization). The direct-fit radius is \(\Req=12.023^{+0.451}_{-0.280}\) km, within \(0.035\) km of both marginalized medians. However, the direct fit assigns much less posterior weight to small-distance, small-spot geometries: the region \(D<1.3\) kpc, \(\rho_1<4^\circ\), and \(\rho_2<5^\circ\) carries \(2.3\%\) of the direct posterior versus \(26\)--\(27\%\) in the marginalized runs. Reintegrating over distance at the saved direct-fit geometries leaves this low-distance probability nearly unchanged, indicating that direct 11D sampling under-explores the narrow small-spot tail.

\begin{table}[tbp]
    \centering\small
    \caption{Injected Values and Posterior Constraints (Medians with Central 68\% Credible Intervals) for the Free Circular Two-hotspot Model.}
    \label{tab:freeposterior}
    \setlength{\tabcolsep}{4pt}
    \renewcommand{\arraystretch}{1.18}
    \begin{tabular}{lrr}
        \toprule
        Parameter             & Injected & Inferred                        \\
        \midrule
        $R_{\rm eq}$ [km]     & 12       & $12.053^{+0.538}_{-0.305}$      \\
        $i$ [deg]             & 65       & $56.03^{+9.30}_{-9.37}$         \\
        $\vartheta_1$ [deg]   & 50       & $58.93^{+8.12}_{-9.81}$         \\
        $\vartheta_2$ [deg]   & 130      & $119.90^{+9.10}_{-8.49}$        \\
        $\delta\varphi$ [deg] & $-20$    & $-19.75^{+0.89}_{-1.02}$        \\
        $\rho_1$ [deg]        & 4        & $5.04^{+1.74}_{-1.73}$          \\
        $\rho_2$ [deg]        & 5        & $6.30^{+2.16}_{-2.17}$          \\
        $k_{\rm B}T_1$ [keV]  & 0.2      & $0.19986^{+0.00136}_{-0.00152}$ \\
        $k_{\rm B}T_2$ [keV]  & 0.18     & $0.17927^{+0.00258}_{-0.00258}$ \\
        $q_D$                 & 1        & $1.636^{+1.323}_{-0.923}$       \\
        $D$ [kpc]             & 1.2      & $1.535^{+0.529}_{-0.521}$       \\
        $\phi_0$ [deg]        & 0        & $-0.147^{+0.554}_{-0.409}$      \\
        \bottomrule
    \end{tabular}
\end{table}

Figure~\ref{fig:freeposterior} also shows the characteristic parameter degeneracies of the circular hotspot model. First, positive correlations appear among the spot angular radii $\rho_1$, $\rho_2$, and the source distance $D$ (equivalently $q_D$). At fixed \(R_{\rm eq}\), the apparent solid angle of a small spot scales approximately as \((R_{\rm eq}\rho_h/D)^2\). A larger distance \(D\) reduces the observed flux, which can be compensated by increasing both spot radii. Second, a pronounced anti-correlation is visible between the observer inclination $i$ and the primary spot colatitude $\vartheta_1$ (alongside a positive correlation between $i$ and $\vartheta_2$ in the opposite hemisphere). To first order, the pulsed modulation amplitude scales with $\sin i \sin\vartheta_h$ \citep{PoutanenBeloborodov2006}, so maintaining a fixed fractional pulse amplitude requires $\vartheta_1$ (in the northern hemisphere, $\vartheta_1 < 90^\circ$) to decrease as $i$ increases, while $\vartheta_2$ (in the southern hemisphere, $\vartheta_2 > 90^\circ$) moves symmetrically toward the equator.

To test how the forward-model approximation affects the inferred radius, we fit a single synthetic circular-hotspot observation generated with numerical photon transfer and NSX table interpolation (NT) using both NT (NT--NT) and the analytic forward model (NT--AF). The inferred radius is \(12.024^{+0.546}_{-0.310}\) km for NT--NT and \(12.049^{+1.167}_{-0.449}\) km for NT--AF (medians and central \(68\%\) credible intervals). Both intervals contain the injected \(12\) km radius and their medians differ by only \(0.025\) km, whereas the posterior probability of \(\Req\geq13\) km increases from \(5.7\%\) to \(19.8\%\) under AF (Figure~\ref{fig:free-radius-crossfit}). In this realization, the forward-model mismatch therefore leaves the median radius well centered while broadening the high-radius tail.

\subsection{Current-heated Polar-cap Model}\label{subsec:currentinference}

We use AF to generate and fit a Poisson realization of \(2{,}455{,}625\) counts, applying the spacelike heating condition of Section~\ref{subsubsec:huang} with \(f_{\rm open}=1\), \(\Delta_f=0\), and \(\kappa=1\) fixed throughout. We sample \(\phi_0\) in cycles and report it in degrees.

\begin{figure*}[tbp]
    \centering
    \includegraphics[width=\linewidth]{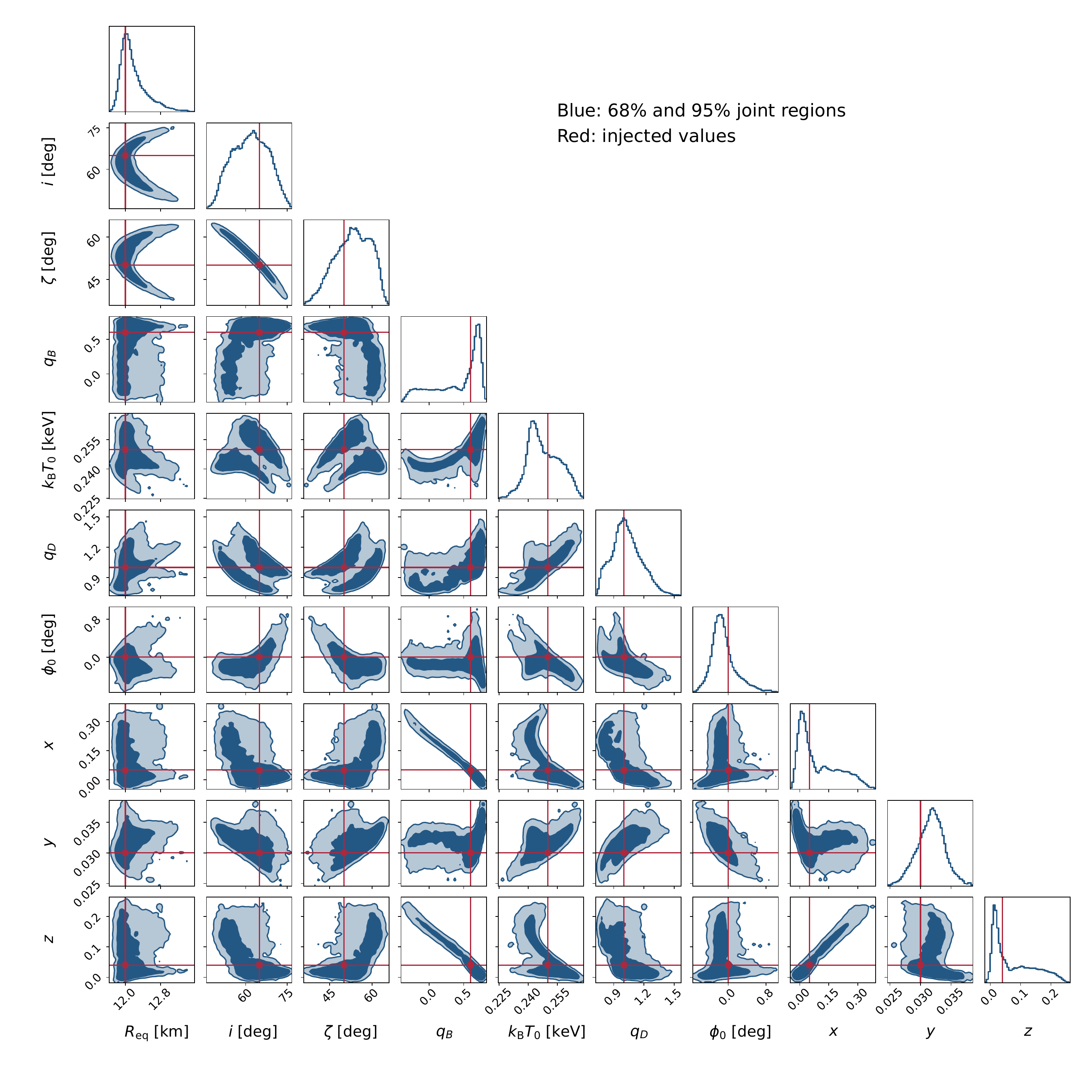}
    \caption{Posterior constraints for current-heated polar caps. Corner plot of the 1D and 2D marginalized posterior distributions (blue) for the current-heated hotspot model, formed by combining the four prior partitions weighted by the product of their prior probability and conditional evidence. Contours enclose 68\% and 95\% of the 2D probability density, and red solid lines mark the injected values. Radius is in km, angles and phase offset in degrees, and the heating scale $k_{\rm B}T_0$ in keV.}
    \label{fig:huangposterior}
\end{figure*}

Because multipolar magnetic-field configurations often exhibit multimodal or curved likelihood ridges in the $(q_B,u_V)$ plane, we partition the prior support of $(q_B,u_V)$ into four disjoint sub-regions split at $q_B=0.5$ and at the innermost $1\%$ of the displacement ellipsoid volume ($u_V=0.01$). Separate nested-sampling runs allocate samples to both small-displacement, quadrupole-dominated configurations and larger-displacement, dipole-dominated configurations. The regional posterior samples are then combined using weights proportional to each region's prior probability $\pi_r$ multiplied by its estimated conditional Bayesian evidence $Z_r$ (where $Z_r$ denotes the regional evidence, distinct from the atmosphere variable $Z$): $w_r = \pi_r Z_r / \sum_s \pi_s Z_s$. We repeated the inference on the same data with the same forward model, using batches of 256 evaluations and \(f_{\rm live}=0.005\). Run~1 used 1200 live points and four networks per region, and Run~2 used 2400 live points and eight networks. The combined effective sample sizes are 10,201 (Run~1) and 10,166 (Run~2). The regional weights agree within 0.73 percentage points (Table~\ref{tab:regionweights}), the combined log evidences differ by 0.031, and the marginal cumulative distributions differ by at most 0.018. Figure~\ref{fig:huangposterior} and Table~\ref{tab:huangposterior} show Run~1.

With the Run~1 settings, a single unpartitioned fit reached a global ESS of 10,036 in 2 h 14 min, compared with 5 h 35 min for the four regions combined, but assigned only \(2.96\%\) of the posterior weight and an ESS of about 26 to the small-displacement, high-\(q_B\) region, which carried \(55.11\%\) and \(54.41\%\) of the weight in Runs~1 and 2. The unpartitioned fit also found high-likelihood samples in the large-displacement tail (\(x>0.15\), \(z>0.10\)), but assigned it \(64.0\%\) of the posterior weight, compared with \(30.2\%\) and \(29.4\%\) in the partitioned runs, showing why comparable global ESS values alone do not establish comparable coverage.

\begin{table}[tbp]
    \centering\small
    \caption{Prior Partitioning and Regional Posterior Weights for the Current-heated Hotspot Inference.}\label{tab:regionweights}
    \setlength{\tabcolsep}{4pt}
    \begin{tabular}{lrrrr}
        \toprule
        $q_B$      & $u_V$      & $\pi_r$ & \shortstack{Run~1          \\$w_r$} & \shortstack{Run~2\\$w_r$} \\
        \midrule
        $[0.5,2]$  & $[0,0.01]$ & 0.00375 & 0.5511            & 0.5441 \\
        $[-2,0.5)$ & $(0.01,1]$ & 0.61875 & 0.4381            & 0.4454 \\
        $[0.5,2]$  & $(0.01,1]$ & 0.37125 & 0.0071            & 0.0069 \\
        $[-2,0.5)$ & $[0,0.01]$ & 0.00625 & 0.0037            & 0.0036 \\
        \bottomrule
    \end{tabular}
\end{table}

Table~\ref{tab:huangposterior} and Figure~\ref{fig:huangposterior} show the combined posterior. The central \(68\%\) radius and distance intervals are \(\Req=12.105^{+0.369}_{-0.173}\) km and \(D=1.210^{+0.093}_{-0.082}\) kpc, both containing the injected values of 12 km and 1.2 kpc. The tighter distance interval is conditional on the adopted magnetic geometry and on fixing \(f_{\rm open}\), \(\Delta_f\), and \(\kappa\), which restricts the freedom in emitting area. The inner high-\(q_B\) and outer low-\(q_B\) regions account for \(55.1\%\) and \(43.8\%\) of the posterior probability in Run~1.

\begin{table}[tbp]
    \centering
    \caption{Injected Parameters and Posterior Constraints (Medians with Central 68\% Credible Intervals) for the Current-heated Hotspot Model.}\label{tab:huangposterior}
    \small
    \setlength{\tabcolsep}{4pt}
    \renewcommand{\arraystretch}{1.18}
    \begin{tabular}{lrr}
        \toprule
        Parameter            & Injected & Inferred                     \\
        \midrule
        $\Req$ [km]          & 12       & $12.105^{+0.369}_{-0.173}$   \\
        $i$ [deg]            & 65       & $61.85^{+6.70}_{-7.17}$      \\
        $\zeta$ [deg]        & 50       & $53.43^{+6.36}_{-7.07}$      \\
        $q_B$                & 0.6      & $0.563^{+0.154}_{-0.597}$    \\
        $k_{\rm B}T_0$ [keV] & 0.25     & $0.2468^{+0.0106}_{-0.0066}$ \\
        $q_D$                & 1        & $1.017^{+0.163}_{-0.133}$    \\
        $D$ [kpc]            & 1.2      & $1.210^{+0.093}_{-0.082}$    \\
        $\phi_0$ [deg]       & 0        & $-0.136^{+0.284}_{-0.182}$   \\
        $x$                  & 0.05     & $0.060^{+0.168}_{-0.057}$    \\
        $y$                  & 0.03     & $0.0318^{+0.0020}_{-0.0024}$ \\
        $z$                  & 0.04     & $0.051^{+0.112}_{-0.038}$    \\
        \bottomrule
    \end{tabular}
\end{table}

Figure~\ref{fig:huangposterior} shows that $q_B$ is anticorrelated with both $x$ and $z$, whereas $x$ and $z$ are positively correlated with each other. This correlation arises because shifting a dipole off-center introduces an effective quadrupolar term when the field is expanded about the stellar center. Specifically, a displacement along the magnetic axis ($x\sin\zeta+z\cos\zeta$) generates an axisymmetric quadrupole component that partially mimics $q_B$. Consistent with this degeneracy, the large-displacement tail at \(x>0.15\) and \(z>0.10\) carries \(30.2\%\) (Run~1) and \(29.4\%\) (Run~2) of the posterior weight, with its highest sampled log likelihood only 2.35 and 2.47 below the respective global maximum, extending smoothly into the interior of the low-\(q_B\) region. By contrast, the out-of-plane displacement $y$ is tightly constrained ($y=0.0318^{+0.0020}_{-0.0024}$ for an injected value of $0.03$), because a shift in the $y$-direction alters the longitudes of the emitting footprints and directly shifts the observed pulse phases. Breaking the remaining in-plane $(q_B, x, z)$ degeneracy observationally requires either tighter independent constraints on $(i,\zeta)$, such as from radio polarization or joint $\gamma$-ray light-curve modeling, or higher-S/N energy-resolved timing data from deep eXTP exposures that can resolve subtle harmonic differences in the off-peak pulse shape.

\section{Conclusions}\label{sec:conclusions}
Combining the analytic oblate Schwarzschild photon-transfer model of \citet{Yang2026} (built on \citealp{Morsink2007} and \citealp{Poutanen2020}) with the closed-form hydrogen-atmosphere intensity parameterization of \citet{ZhaoXu2026}, we have constructed an explicit approximate analytical expression for the observed spectral flux from a point-like emitting region on a rotating neutron star. Integrated over the visible surface, this local flux expression decouples relativistic photon transport and atmospheric beaming from the surface temperature distribution and applies directly to extended emitting regions of arbitrary shape and temperature profile, demonstrated here on uniform-temperature circular hotspots and magnetospheric current-heated polar caps.

Against numerical ray tracing and four-dimensional NSX table interpolation, the analytic OS photon transfer agrees to better than $0.1\%$, so the percent-level energy--phase residuals arise almost entirely from the closed-form atmosphere fit. Energy integration lowers these differences to $1\%$--$1.4\%$ in the 0.3--1.5 keV band profiles, and folding through the eXTP response produces percent-level count differences. For the circular-hotspot observation generated with NT, fitting with AF shifts the radius median by only $0.025$ km and increases the posterior weight at larger radii. Relative to tabulated NT, AF reduces evaluation time by factors of 1.22 for point spots and 1.87 and 1.93 for H1 and H2.

In GPU-accelerated Bayesian applications to synthetic eXTP observations, both hotspot prescriptions recover the injected stellar radius while exhibiting distinct geometric degeneracies. For circular hotspots, flux normalization couples spot angular radii to source distance and pulse modulation couples observer inclination to spot colatitude, and semianalytic distance marginalization accelerates sampling and improves coverage of small-spot geometries. For current-heated polar caps, an in-plane magnetic-source displacement mimics an axisymmetric quadrupole and produces a real low-$q_B$, large-displacement branch, whereas out-of-plane displacement shifts the footprint longitudes and is tightly constrained by pulse phase.

The flux comparisons and synthetic fits use intensities for a passively cooling, unmagnetized NSX hydrogen atmosphere, including for the current-heated temperature maps. For the current-heated polar caps, we also restrict heating to spacelike current regions following \citet{Lockhart2019}. In off-center multipolar fields, omitting volume return-current heating can alter the emitting footprint \citep{HuangChen2025}. In the synthetic fits we hold the stellar mass $M$ and background rate fixed and use one noise realization per model. Before applying the model to NICER or eXTP data, we will need to test more simulated observations generated by the numerical model, allow the mass and background to vary, and assess the intensity formula for atmospheres heated by return currents or with other compositions.

\section*{Declaration of generative AI and AI-assisted technologies in the writing process}
During the preparation of this manuscript, the authors used OpenAI Codex to improve the language and clarity of the text. After using this tool, the authors reviewed and edited the content as needed and take full responsibility for the content of the published article.

\bibliographystyle{PHEA}
\bibliography{reference}

\begin{appendix}
\section{Continuation for Initially Ingoing Rays}\label{app:ingoing}

On an oblate neutron-star surface, photons emitted near the visible limb can be launched slightly inward relative to the local radial vector ($\alpha>\pi/2$) while still escaping to infinity past a turning point outside the star. Let $\psi_{\rm t}$ denote the bending angle at tangency ($\alpha=\pi/2$), and let $a_{\rm out}(\psi)=\cos\alpha_{\rm out}(\psi)$, $\mathcal J_{\rm out}(\psi)$, and $\tau_{\rm out}(\psi)=c\Delta t_{\rm local,out}(\psi)/R$ denote the outgoing-branch emission cosine, lensing Jacobian, and dimensionless local time delay evaluated from Equations~(6)--(8)  and \citet{Yang2026}.

On the initially ingoing branch ($\psi>\psi_{\rm t}$), our implementation reflects the bending angle about tangency to $\psi_{\rm m}=2\psi_{\rm t}-\psi$ and sets
\begin{equation}
    \cos\alpha(\psi)=-a_{\rm out}(\psi_{\rm m}),\qquad
    \mathcal J_{\rm in}(\psi)=\mathcal J_{\rm out}(\psi_{\rm m})\frac{\sin\psi_{\rm m}}{\sin\psi}.
    \label{eq:ingoing_bending}
\end{equation}
The dimensionless local delay is continued as
\begin{equation}
    \tau_{\rm in}(\psi)=\tau_{\rm out}(\psi_{\rm m})+\frac{2(\psi-\psi_{\rm t})}{\sqrt{1-u}}.
    \label{eq:ingoing_delay}
\end{equation}
At tangency ($\psi=\psi_{\rm t}$), both $\cos\alpha$ and its first derivative remain continuous, while the linear term in Equation~\eqref{eq:ingoing_delay} preserves the limiting tangential delay slope $1/\sqrt{1-u}$. All delays across the oblate surface are referenced to a common zero defined by a radial photon emitted at $\Req$ by adding the radial propagation offset
\begin{equation}
    \Delta t_{\rm rad}(R)=\frac{1}{c}\left[\Req-R+R_{\rm S}\ln\left(\frac{\Req-R_{\rm S}}{R-R_{\rm S}}\right)\right],
    \label{eq:radial_delay}
\end{equation}
where $R_{\rm S}=2GM/c^2$.

Equations~\eqref{eq:ingoing_bending} and \eqref{eq:ingoing_delay} provide an approximate continuation rather than the exact Schwarzschild turning-point construction. In the exact approach, symmetry about the periastron turning-point radius $p$ gives $\psi=2\psi_{\max}-\psi(R,\pi-\alpha)$ with $\psi_{\max}=\psi(p,\pi/2)$ (\citealp[Sect.~2.1]{Poutanen2020}; \citealp[Eq.~3]{Salmi2018}), and the arrival delay follows analogously from the same symmetry \citep[Eq.~12]{Salmi2018}. Because $p$ follows in closed form from the impact parameter, the exact turning-point construction is equally analytic and inexpensive, and can be adopted in future implementations.

\section{Numerical Reference Settings and Boundary Diagnostics}\label{app:numerical}

\subsection{Numerical Reference Settings and Timing Environment}\label{app:nt_settings}

In all NT calculations, $\log I$ is linearly interpolated along each of the four NSX table axes $\log \Teff$, $\log g$, $\mu'$, and $\log(E'/k_{\rm B}\Teff)$, and Schwarzschild light bending and arrival delay are interpolated from precomputed propagation tables in $(u,\cos\psi)$ with $193\times4097$ (working) and $385\times8193$ (refined) nodes, reusing the table at fixed $(M,\Req)$. To verify propagation-table accuracy on the point-spot benchmark of Figure~1, we also evaluated photon transfer by direct geodesic integration using 128-point Gauss--Legendre quadrature (including the emission-to-turning-point segment for initially ingoing rays), 43 bisection steps for the emission direction, centered differencing for the lensing Jacobian, and a fourth-order Runge--Kutta check for oblate-surface occultation. Tabulated NT agrees with direct integration to a relative $L_2$ difference of $1.79\times10^{-8}$. Doubling the quadrature order to 256 changes the direct-integration flux by a relative RMS of $2.7\times10^{-11}$, and refining the maximum occultation step from $0.005$ to $0.00125$ rad has no measurable effect.

All timings in Table~\ref{tab:validation_summary} were measured in double precision compiled with GCC \texttt{-O3} on a single core of an Intel Xeon Gold 6248R server, excluding initialization. Point-spot timings are medians over 31 alternating rounds, and extended-cap timings (H1 and H2) are medians over seven interleaved rounds after one warm-up per method. In a separate 31-round Xeon check, direct geodesic integration required $31.933$ ms (IQR $31.912$--$31.979$ ms) versus $0.501$ ms (IQR $0.489$--$0.511$ ms) for AF. The energy-grid scaling comparison between AF and AT in Section~3.3 was run with the same compiler flags on a single thread of an Intel Core i7-14650HX across 23 interleaved rounds, giving median runtimes of $0.336$, $0.607$, and $0.928$ ms for AF versus $0.426$, $1.123$, and $1.913$ ms for AT at 24, 120, and 240 incident-energy bins.

\FloatBarrier
\subsection{Atmosphere Boundary Handling and Cold-Edge Tests}\label{app:boundary}

Outside the analytic atmosphere calibration domain of Section~2.3 ($0.02\leq k_{\rm B}\Teff\leq0.45$ keV, $0.1\leq E'\leq3$ keV, $E'/k_{\rm B}\Teff\leq30$, $13.7\leq\log_{10}[g/({\rm cm\,s^{-2}})]\leq14.6$, and $\mu'\geq0.2$), AF continues evaluating the closed-form intensity formula while excluding inactive or zero-temperature surface elements. Table~\ref{tab:outofdomain} summarizes the fraction of phase-averaged 0.3--1.5 keV AF energy flux originating outside this domain for all three validation benchmarks. In every case, out-of-domain emission accounts for $1.2\%$--$2.1\%$ of the band flux and arises almost exclusively from grazing angles ($\mu'<0.2$), where projected-area weighting suppresses the net flux contribution. Only H1 has a measurable high-energy tail above $\xi=30$ ($3.8\times10^{-4}\%$), and no sampled flux lies outside the temperature, emitted-energy, or surface-gravity bounds.

\begin{table}[!htbp]
    \centering\small
    \caption{Fraction of Phase-averaged 0.3--1.5 keV AF Energy Flux Emitted Outside the Analytic Calibration Domain of Section~2.3. Overlapping conditions are counted once in the total. No sampled flux lies outside the temperature, emitted-energy, or surface-gravity bounds.}
    \label{tab:outofdomain}
    \begin{tabular}{@{}lrrr@{}}
        \toprule
        Case              & Total [\%] & $\mu'<0.2$ [\%] & \shortstack{$E'/k_{\rm B}\Teff>30$\\{}[\%]} \\
        \midrule
        Two-spot (Fig.~1) & 2.145      & 2.145           & 0                           \\
        H1                & 1.681      & 1.680           & $3.8\times10^{-4}$          \\
        H2                & 1.199      & 1.199           & 0                           \\
        \bottomrule
    \end{tabular}
\end{table}

For the numerical reference NT, any query outside the NSX table limits in temperature, surface gravity, or energy ratio (or hitting a missing interpolation cell) invalidates the entire flux evaluation. For the extended caps, $\log I$ is linearly continued below the tabulated angular grid.

Using the spacelike-current heating mask of Section~2.5.2, we folded the emission from surface elements with $k_{\rm B}\Teff<0.01085$ keV or $E'/k_{\rm B}\Teff>100$ through the eXTP response. At the injection heating scale $k_{\rm B}T_0=0.25$ keV, these elements contribute zero expected source counts on the adopted quadrature grid (out of 2,321,878 expected source counts). Lowering the heating scale to $0.05$ keV at the same geometry gives $1.66\times10^{-3}$ out of $989.16$ expected source counts ($1.68\times10^{-4}\%$). The denominators include only source counts in the detector band, excluding background.
\end{appendix}
\end{document}